%% file: main.tex
\documentclass[sigconf]{acmart}

\input{macros}
\acmConference[ASIA CCS '27]{ACM Asia Conference on Computer and Communications Security}{2027}{Macau, China}
\acmYear{2027}
\acmBooktitle{ACM Asia Conference on Computer and Communications Security (ASIA CCS '27)}
\renewcommand{\S}{Section~}
\begin{document}

\title{Caught, Missed, or Mislabeled? An Audit of Dynamic Chrome Extension Analysis}


\author{Duong-Tien Tran}
\affiliation{\institution{Ho Chi Minh City University of Technology (HCMUT), VNU-HCM}\city{Ho Chi Minh City}\country{Vietnam}}
\email{tien.tran2213442bku@hcmut.edu.vn>}
\author{Phat T. Tran-Truong}
\affiliation{\institution{Ho Chi Minh City University of Technology (HCMUT), VNU-HCM}\city{Ho Chi Minh City}\country{Vietnam}}
\email{phatttt@hcmut.edu.vn}
\author{Xuan-Bach Le}
\affiliation{\institution{Ho Chi Minh City University of Technology (HCMUT), VNU-HCM}\city{Ho Chi Minh City}\country{Vietnam}}
\email{lexuanbach@hcmut.edu.vn}
\author{Duc-Ly Vu}
\affiliation{\institution{Thu Dau Mot University}\city{Ho Chi Minh City}\country{Vietnam}}
\email{lyvd@tdmu.edu.vn}

\begin{abstract}
\input{sections/00-abstract}
\end{abstract}


\maketitle

\input{sections/01-introduction}
\input{sections/02-background}
\input{sections/03-methodology}
\input{sections/04-datasets}
\input{sections/06-results}
\input{sections/07-discussion}
\input{sections/08-related-work}
\input{sections/09-threats}
\input{sections/10-conclusion}

\bibliographystyle{ACM-Reference-Format}
\bibliography{bib/references}

\appendix
\input{sections/appendix-open-science}
\input{sections/appendix-ethics}

\end{document}

%% file: macros.tex
\usepackage{booktabs}
\usepackage{multirow}
\usepackage{tabularx}
\usepackage{xcolor}
\usepackage{tikz}
\usepackage[table]{xcolor}
\usetikzlibrary{arrows.meta,positioning}

\newcommand{\sys}{XtLens}
\newcommand{\flagged}{\textit{Flagged}}
\newcommand{\review}{\textit{Review suggested}}
\newcommand{\cfg}[1]{\textsc{#1}}          
\newcommand{\dname}[1]{\texttt{#1}}         

\newcommand{\takeaway}[1]{\smallskip\noindent\fbox{\parbox{\dimexpr\linewidth-2\fboxsep-2\fboxrule}{\textbf{Takeaway.} #1}}\smallskip}

%% file: sections/00-abstract.tex
Malicious browser extensions are removed from the Chrome Web Store monthly,
and public lists of their identifiers are widely used as ground truth in
security research. Because static inspection is often hindered by code
obfuscation and dynamically loaded payloads, executing extensions to observe
their runtime behaviour offers a direct way to expose hidden threats. However,
the empirical boundaries of runtime inspection remain unclear, prompting us to
investigate what dynamic analysis can and cannot detect in removed extensions,
and why. To answer this, we build \sys{}, an open dynamic-analysis system for
Manifest~V3 extensions that runs each sample in an isolated container,
stimulates it with targeted sites, authenticated bait pages, and its own user
interface, attributes network requests and page modifications to their
origins, and scores behaviour for review. Evaluating \sys{} across 632
real-world extensions (229 labelled malicious from public archives and 403
from the Chrome Web Store) reveals three key findings. \textit{First,} public
aggregator lists are noisy ground truth: \sys{} flags about 3\% of
aggregator-labelled extensions, and a two-rater audit shows that 19 of 20
sampled misses contain no malicious logic in the analysed version while none
of the flagged aggregator samples constituted actual malware. \textit{Second,} runtime
analysis uncovers undisclosed privacy violations in active store extensions,
identifying a popular extension (about 300{,}000 users) exfiltrating every
visited URL alongside a persistent identifier beyond its privacy policy
disclosures, whereas flags on benign extensions largely reflect disclosed
features such as URL reputation checks. \textit{Third,} misses stem from concrete
coverage blind spots rather than sandbox evasion: closing these gaps increased
detection on a fresh sealed set from nine to 12 of 33 extensions, and from six to nine
of 12 for packages containing visible malicious code. Collectively, these
results indicate that malware labels should specify both the package version
and removal rationale, and that behavioural scores are best used to
prioritise human review.

%% file: sections/01-introduction.tex
\section{Introduction}
\label{sec:intro}

Browser extensions execute with privileged access to visited pages, session cookies, and browsing history, making them high-value targets for attackers. In a longitudinal study of the Chrome Web Store, Hsu et al.\ identified 26{,}014 security-noteworthy extensions, many of which remained available for extended periods~\cite{hsu2024cws}. Threats continue to propagate through legitimate distribution channels: developer accounts are compromised via phishing, established extensions are acquired by malicious actors, and a single silent update can weaponise an otherwise trusted package~\cite{youvechanged}. For instance, in December 2024, attackers phished a Cyberhaven employee, hijacked its Chrome Web Store account, and published version 24.10.4 to exfiltrate passwords and session tokens; browsers automatically installed this update before it was remediated the following day, leaving only that single version malicious~\cite{cyberhaven2024,cyberhavenblog2024}.

Dynamic analysis provides a natural defence against such supply-chain compromises by executing extensions to observe their runtime behaviour, thereby bypassing static code obfuscation. Although prior systems demonstrate that dynamic inspection can surface suspicious extensions~\cite{hulk,arcanum,bui2023inconsistencies}, they typically report only the volume of flagged items rather than quantifying false negatives or diagnosing why known threats go undetected. Furthermore, existing evaluations rely on lists of extension IDs labelled as malicious by app stores, security vendors, or public aggregators~\cite{sentry,rosenzweig}. Because these labels are bound to extension IDs whereas malicious payloads reside in specific versions, a false negative in dynamic analysis remains ambiguous: it is unclear whether the analysis framework failed, the extension evaded detection, or the analysed package version simply contained no malicious code.

Two false negatives from our data (\S\ref{sec:rq3}) illustrate why distinguishing between these causes is critical. The first extension is labelled as malware by a public aggregator and received a low risk score from our prototype; manual inspection revealed a benign game template requesting no permissions, whose sole remote network activity fetches an operator advertising banner rendered within its own extension page. Conversely, the second extension, which was removed by Google for malware and preserved in public archives, ships a declarative static ruleset that strips Content Security Policy headers across all pages. Our initial prototype missed this threat because it monitored only rules registered dynamically at runtime. These two misses stem from fundamentally different root causes and require distinct remedies: one in dataset labelling, and the other in analysis coverage.

These challenges raise three fundamental questions about the empirical boundaries of runtime inspection in modern Manifest~V3 (MV3) ecosystems. First, because prior evaluations report alert volume rather than recall against labelled threats, it remains unclear how effective dynamic analysis is on real-world packages and which runtime mechanisms drive detection. Hence our first question:
\begin{itemize}
\item \textbf{RQ1:} \textit{How many labelled malicious extensions does dynamic analysis flag, and which components contribute?}
\end{itemize}
Second, a detector that flags known threats is only practical in deployment if it does not overwhelm human reviewers with false alarms on benign software. Hence our second question:
\begin{itemize}
\item \textbf{RQ2:} \textit{How many benign extensions does it flag or suggest for review, and what precision can an analyst expect at realistic base rates?}
\end{itemize}
Third, because ID-level labels conflate clean versions with malicious ones and static rulesets can bypass runtime hooks, headline detection numbers alone cannot separate label noise from genuine technical limitations. Hence our third question:
\begin{itemize}
\item \textbf{RQ3:} \textit{What do flags and misses correspond to: malware, policy violations, legitimate features, or blind spots of the analysis?}
\end{itemize}

To answer these questions, we present \sys{}, an open dynamic-analysis system for MV3 extensions, and use it to investigate what runtime inspection observes in labelled malicious extensions and why it misses the remainder. \sys{} executes each extension inside an isolated, fresh container running an unmodified browser. It stimulates execution via targeted websites, authenticated bait pages populated with traceable honey credentials and tokens, and the extension's native user interface. The framework attributes network requests and DOM modifications to their originating contexts via asynchronous call stacks and computes behavioural risk scores to prioritise analyst review. We evaluate \sys{} across 632 real-world extensions, comprising 229 labelled malicious samples across four sealed sets and 403 extensions from the Chrome Web Store, executing every sample with live Internet access under selection criteria and an analysis plan fixed prior to inspecting results, followed by a two-sided manual audit of both flagged alerts and missed packages.

To our knowledge, this is the first study to explain why dynamic analysis misses labelled malicious extensions by auditing both what it misses and what it flags. Prior systems report alert volumes, while metadata studies highlight label noise; we connect both with runtime evidence and make the following contributions:
\begin{itemize}
\item A sealed evaluation on four malicious and three benign sets, with criteria and analysis plan fixed in advance and all results reported, showing that detection depends on the source and version of the label (\S\ref{sec:rq1}, \S\ref{sec:rq2}).
\item A two-sided audit of flags and misses that separates label problems from analysis problems, yields a catalogue of five blind spots validated on a fresh set, and uncovered undisclosed history collection in a popular extension (\S\ref{sec:rq3}).
\item \sys{}, an open dynamic-analysis system for MV3 extensions with target-aware stimuli, signed-in bait, asynchronous attribution, and scores recomputable from saved traces (\S\ref{sec:extprobe}).
\item Recommendations for version-aware labels and for how dynamic-analysis results should be reported and used (\S\ref{sec:discussion}).
\end{itemize}


%% file: sections/02-background.tex
\section{Background}
\label{sec:background}

This section introduces the MV3 extension architecture and the server-steered behaviour it permits (\S\ref{sec:bg-mv3}), examines how extensions evolve across the store life cycle (\S\ref{sec:bg-lifecycle}), categorises external threat labels and their version granularity (\S\ref{sec:bg-labels}), and outlines the core technical challenges of dynamic extension analysis (\S\ref{sec:bg-dynamic}).

\subsection{Manifest~V3 and Server-Steered Behaviour}
\label{sec:bg-mv3}

A Chrome extension is distributed as a signed archive (CRX) containing a \texttt{manifest.json} file alongside scripts, HTML pages, and static assets; the manifest declares the extension's internal components and the resources they may access. Under MV3, persistent background pages are replaced by an event-driven \emph{service worker}, which lacks direct DOM access and is started and terminated on demand by the browser. \emph{Content scripts} execute within web pages matching URL patterns declared in the manifest and share the host page's DOM, whereas \emph{extension pages} (such as popups, options views, and new-tab overrides) execute with full extension privileges. Access to browser APIs (e.g., \texttt{tabs}, \texttt{cookies}, \texttt{history}) and external origins is governed by declared \emph{permissions} and \emph{host permissions}. Furthermore, MV3 prohibits remotely hosted code and replaces blocking \texttt{webRequest} interception with declarative network rules (\texttt{declarativeNetRequest}), which may be bundled statically in the package or registered dynamically at runtime.

Prohibiting remotely hosted code does not prevent an extension from fetching remote \emph{data} and allowing that payload to govern runtime actions~\cite{palant2025remote}. As a running example, consider a shopping-assistant extension granted the \texttt{tabs} permission. Whenever the user navigates to a web page, the service worker transmits the visited URL to the vendor's backend; if the server returns an affiliate link, the extension redirects the active tab through that link to earn a commission. The packaged code contains no inherently malicious logic, consisting solely of a URL upload and a server-directed navigation handler. Consequently, whether the extension operates as a legitimate utility, a policy violation, or spyware depends on user disclosure, the specific payload returned by the server, and the recipient of the commission. We refer to this architectural pattern as \emph{server-steered} behaviour. Because the decision logic resides on the remote server, static inspection of the package alone is insufficient to evaluate such extensions; their behaviour must be observed during execution.

\subsection{Updates and the Store Life Cycle}
\label{sec:bg-lifecycle}

Extension packages are also mutable over time because browsers silently poll the Chrome Web Store and install updates without user intervention. Although the store screens every newly uploaded or updated package~\cite{webeval}, an established benign extension can turn malicious in a single release following developer account compromise or ownership transfer~\cite{youvechanged}, as illustrated by the Cyberhaven incident (\S\ref{sec:intro}). Once Google removes an extension, the store ceases serving all historical versions, forcing researchers to rely on prior crawls or third-party archives such as Chrome-Stats~\cite{hsu2024cws,rosenzweig}, which frequently have incomplete version coverage~\cite{youvechanged}. Consequently, the archived package available for analysis often differs from the specific version that triggered removal, making explicit version reporting essential in empirical evaluations.

\subsection{Label Sources and Version Granularity}
\label{sec:bg-labels}

Version discrepancies directly affect evaluation methodology because labels originate from heterogeneous sources with differing inclusion criteria. Google classifies removed extensions into \emph{malware}, \emph{policy violation}, or \emph{minor policy violation}~\cite{simext}. In the academic literature, Hsu et al.\ group extensions exhibiting malware, policy violations, or vulnerable code under the umbrella of \emph{security-noteworthy extensions} (SNE)~\cite{hsu2024cws}. Meanwhile, security vendors publish campaign reports identifying implicated extension IDs, and public aggregators compile these identifiers into categorised feeds such as malware, adware, or search hijacking~\cite{sentry}. Throughout this paper, we use \emph{label} to denote any such external classification. Crucially, external labels are bound to an extension \emph{ID}, whereas malicious logic resides in a specific package \emph{version}: a single ID may distribute both benign and malicious releases across its lifetime, and the snapshot preserved in public archives may not match the reported release. To prevent conflating disparate definitions and version histories, we keep label sources distinct and report evaluation metrics separately for each source.

\subsection{Challenges of Dynamic Analysis}
\label{sec:bg-dynamic}

Dynamic analysis avoids the limitations of static code inspection by executing an extension inside an instrumented browser and recording runtime telemetry, including network requests, DOM modifications, tab navigations, storage operations, and browser API calls. Three fundamental challenges complicate this approach:
\begin{enumerate}
    \item \textbf{Behavioural Elicitation:} Many extensions remain dormant until specific conditions are met, activating only on targeted websites, after time delays, following user interactions, or upon user authentication~\cite{hulk}.
    \item \textbf{Action Attribution:} Because content scripts and host web pages share the DOM of the same tab, network requests and DOM mutations must be accurately traced back to their initiating principal~\cite{bui2023inconsistencies}.
    \item \textbf{Temporal Observation Limits:} A single dynamic run captures only one execution snapshot; a server-steered extension appears benign if its command server returns an empty or benign configuration during the run.
\end{enumerate}

\sys{} addresses the first two challenges through targeted runtime stimuli and asynchronous attribution (\S\ref{sec:method}). The third challenge remains an inherent limitation of single-run dynamic analysis. For this reason, \sys{} does not emit binary malware verdicts; instead, it computes a behavioural \emph{score} to prioritise extensions for human triage, and our manual audit examines how often this limit explains a miss (\S\ref{sec:rq3}).

%% file: sections/03-methodology.tex
\section{Methodology}
\label{sec:method}
\label{sec:extprobe}

Given a browser extension package, \sys{} produces a comprehensive execution trace, a structured inventory of observed behaviours supported by concrete runtime evidence, and a behavioural risk score. As illustrated in Figure~\ref{fig:arch}, the framework operates in three sequential stages: it first synthesises a target-aware execution plan from static package artifacts (\S\ref{sec:plan}), executes the extension inside an instrumented sandbox under a fixed sequence of stimuli (\S\ref{sec:run}), and finally performs offline context attribution and behavioural scoring over the recorded trace (\S\ref{sec:score}).

\input{figures/arch}

\subsection{Target-Aware Execution Planning}
\label{sec:plan}

Prior to dynamic execution, \sys{} inspects the extension package statically to identify where and how to elicit its runtime functionality. Specifically, it parses \texttt{manifest.json} and packaged JavaScript files using \texttt{tree-sitter} to extract three classes of artifacts: target hosts (derived from host permissions, content-script match patterns, and embedded URLs), declared extension pages, and declarative static network rules. From these artifacts, \sys{} synthesises a run plan specifying which external pages to visit, which simulated bait environments to serve, and which user-interface elements to exercise. Without target-aware guidance, a dynamic harness visits only generic test pages on which conditional extensions remain dormant; for instance, an extension whose content script matches a single e-commerce domain will exhibit its behaviour only when visiting that host. Crucially, this static extraction serves solely to guide runtime exploration and contributes zero weight to the final behavioural risk score.

\subsection{Instrumented Sandbox Execution and Stimulation}
\label{sec:run}

To observe runtime behaviour safely and reproducibly, \sys{} executes the run plan inside an ephemeral, isolated container configured with a non-root user, dropped Linux capabilities, a strict \texttt{seccomp} profile, and the Chromium sandbox enabled. Within this environment, Chrome for Testing runs in headed mode inside a virtual display and is automated via Playwright. \sys{} attaches to the Chrome DevTools Protocol prior to loading the extension, ensuring complete visibility into the background service worker from its initial instruction. Throughout execution, the instrumentation records HTTP/HTTPS requests and WebSocket frames, DOM mutations, dynamic script injections, tab and navigation events, storage writes, and invocations of sensitive browser APIs. The extension is granted live Internet access, except for simulated bait hosts (served locally by \sys{}) and real identity providers (whose authentication endpoints are blocked). Furthermore, an enterprise browser policy prevents the extension from configuring a custom proxy, ensuring that all outbound traffic is captured reliably at the network layer. Each execution starts from a fresh container instance so that no browser or storage state persists across runs.

Because many extensions activate malicious payloads only under specific environmental or user-interaction triggers~\cite{hulk}, \sys{} drives execution through a fixed five-phase stimulus sequence and tags every recorded event with any stimulus active within the preceding 10-second window:
\begin{enumerate}
    \item \textbf{Installation and Onboarding:} \sys{} installs the extension and automatically interacts with any initial onboarding or consent pages.
    \item \textbf{Target-Host Exploration:} It navigates to generic web pages populated with honey form fields, followed by pages on the specific target hosts extracted during the planning stage.
    \item \textbf{Authenticated Bait Interaction:} It serves local bait pages mimicking authenticated sessions of popular web services, embedding unique honey cookies, session tokens, and account metadata so that any subsequent exfiltration can be traced unambiguously.
    \item \textbf{Extension Interface Exercising:} It opens the extension's popup, options, and new-tab pages, interacts with UI controls, and submits honey credentials into the extension's native login form.
    \item \textbf{Idle Observation:} Finally, it maintains the browser in an idle state for an extended observation window to capture delayed or timer-driven activity.
\end{enumerate}

These stimulus tags link each observed action to its preceding trigger, allowing an analyst to determine, for example, whether a network transmission occurred immediately upon installation or only after visiting an authenticated bait page.

\subsection{Context Attribution and Behavioural Scoring}
\label{sec:score}

Once execution concludes, the complete telemetry trace is persisted to disk, and all downstream analysis operates strictly on this saved artifact. Decoupling collection from scoring allows detector logic to be refined and re-evaluated without re-executing extensions.

\paragraph{Context Attribution.}
Because content scripts and host web pages share the DOM of browser tabs, attributing observed actions to the responsible principal is essential. \sys{} captures asynchronous call stacks up to 32 frames deep and attributes a runtime event to the extension whenever at least one stack frame originates from extension code. Similarly, for newly opened tab documents, \sys{} credits the navigation to the extension only when explicit telemetry confirms that the extension initiated it, preventing benign user or page navigations that incidentally match a bait URL from being misattributed. Events whose origin cannot be established through either mechanism are labelled as unknown and excluded from extension behaviour.

\paragraph{Detector Scoring and Thresholds.}
Next, a suite of behavioural detectors maps attributed events into discrete findings supported by concrete trace evidence (summarised in Table~\ref{tab:detectors}). Each detector contributes the maximum weight among its triggered findings, and the aggregate risk score is computed as the sum across all active detectors, capped at 100. Using thresholds calibrated on development data prior to opening any held-out test set, packages scoring 40 or higher are classified as \flagged{}, whereas those scoring between 15 and 39 are queued for \review{}.

The detector weights reflect the evidentiary strength of each behaviour. Any single high-confidence detector weighted 40 or above—such as the exfiltration of a honey credential or session token—reaches the \flagged{} threshold independently, whereas weaker indicators, such as opening an unsolicited tab or injecting a script, trigger a flag only in combination (for example, when three 15-point signals co-occur). Static package properties, such as broad manifest permissions, are surfaced in the report for context but add zero points to the score, ensuring that an extension exhibiting no dynamic activity scores 0. For every finding, the report records the underlying forensic evidence—including destination host, transmitted payload excerpt, initiating stack context, and preceding stimulus—enabling analysts to verify each alert directly against the trace. Consequently, the score prioritises extensions for human triage rather than serving as an automated malware verdict.

\paragraph{Exfiltration Boundary Rules.}
To distinguish covert data exfiltration from legitimate authentication workflows, scoring enforces two boundary rules over network transmissions:
\begin{enumerate}
    \item \textbf{Cross-Context Honey Exfiltration:} Any honey token or credential transmitted outside the specific origin for which it was provisioned is classified as exfiltration, even if the destination is the extension's own backend.
    \item \textbf{First-Party Credential Submission:} Submitting the extension's own honey login credentials to its legitimate backend (defined by its declared homepage and sign-in hosts rather than third-party target hosts) is treated as expected authentication and incurs zero penalty.
\end{enumerate}

Collectively, these two rules prevent false positives on benign extensions offering user accounts while ensuring that extensions targeting sensitive services (such as webmail providers) cannot covertly exfiltrate third-party session data to their own servers.

\input{tables/detectors}

%% file: figures/arch.tex
\definecolor{xlBlue}{HTML}{0072B2}
\definecolor{xlOrange}{HTML}{D55E00}
\definecolor{xlGreen}{HTML}{009E73}
\definecolor{xlInk}{HTML}{333333}
\tikzset{
  xl/stage/.style={rounded corners=4pt, fill=#1!7, draw=#1!45, line width=0.5pt},
  xl/box/.style={rounded corners=2.5pt, fill=white, draw=#1!70, line width=0.7pt,
    minimum height=8.5mm, text width=2.25cm, align=left, inner sep=1.5pt,
    text=xlInk, font=\scriptsize},
  xl/data/.style={xl/box=#1, dashed, fill=#1!4},
  xl/arr/.style={-{Stealth[length=1.8mm]}, line width=0.7pt, draw=xlInk!80},
  xl/lbl/.style={font=\bfseries\scriptsize, text=#1!85!black},
  pics/xlcube/.style={code={
    \fill[#1!25] (0,0.13)--(0.13,0.2)--(0.26,0.13)--(0.13,0.06)--cycle;
    \fill[#1!55] (0,0.13)--(0.13,0.06)--(0.13,-0.1)--(0,-0.03)--cycle;
    \fill[#1!80] (0.26,0.13)--(0.13,0.06)--(0.13,-0.1)--(0.26,-0.03)--cycle;}},
  pics/xlglass/.style={code={
    \draw[#1, line width=0.9pt] (0.1,0.08) circle (0.08);
    \draw[#1, line width=1.3pt, line cap=round] (0.16,0.02)--(0.26,-0.08);}},
  pics/xllist/.style={code={
    \draw[#1, line width=0.6pt, rounded corners=0.5pt] (0,-0.1) rectangle (0.22,0.18);
    \foreach \y in {0.11,0.04,-0.03}{\draw[#1, line width=0.6pt] (0.04,\y)--(0.18,\y);}}},
  pics/xlbrowser/.style={code={
    \draw[#1, line width=0.7pt, rounded corners=1pt] (0,-0.1) rectangle (0.28,0.18);
    \fill[#1] (0,0.11) rectangle (0.28,0.18);
    \foreach \x in {0.04,0.08,0.12}{\fill[white] (\x,0.145) circle (0.012);}}},
  pics/xlcursor/.style={code={
    \fill[#1] (0,0.18)--(0,-0.08)--(0.06,-0.02)--(0.11,-0.11)--(0.15,-0.09)--(0.1,0)--(0.18,0)--cycle;}},
  pics/xldoc/.style={code={
    \draw[#1, line width=0.6pt, line join=round] (0,-0.1)--(0,0.18)--(0.14,0.18)--(0.21,0.11)--(0.21,-0.1)--cycle;
    \draw[#1, line width=0.6pt] (0.14,0.18)--(0.14,0.11)--(0.21,0.11);
    \foreach \y in {0.05,-0.01,-0.06}{\draw[#1, line width=0.5pt] (0.04,\y)--(0.17,\y);}}},
  pics/xlfunnel/.style={code={
    \fill[#1] (0,0.17)--(0.26,0.17)--(0.16,0.04)--(0.16,-0.1)--(0.1,-0.06)--(0.1,0.04)--cycle;}},
  pics/xlgauge/.style={code={
    \draw[#1!35, line width=1.6pt] (0,0) arc (180:0:0.13);
    \draw[#1, line width=1.6pt] (0,0) arc (180:60:0.13);
    \draw[xlInk, line width=0.8pt, line cap=round] (0.13,0)--(0.2,0.09);
    \fill[xlInk] (0.13,0) circle (0.02);}},
}
\newcommand{\xlnode}[6]{
  \node[#3=#4] (#1) at #2 {\hspace*{4.4mm}\parbox[c]{1.72cm}{\raggedright\linespread{0.9}\selectfont #6}};
  \pic at ([xshift=1.4mm, yshift=-0.4mm]#1.west) {#5=#4};}

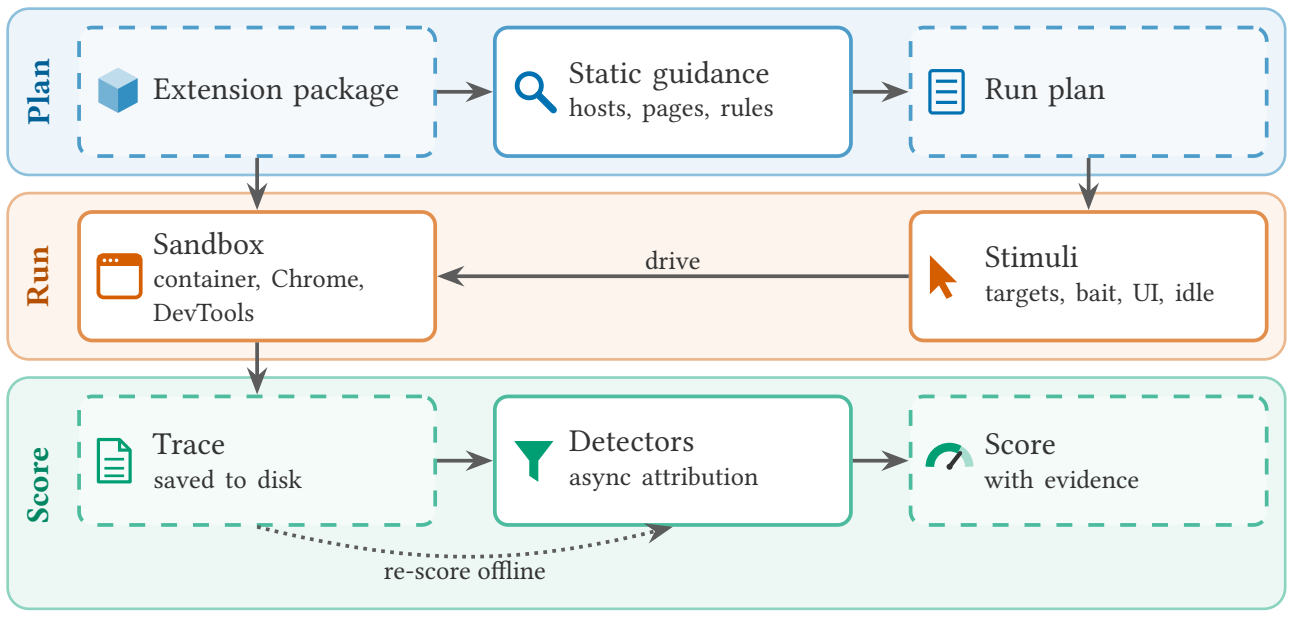
\begin{figure}[t]
\centering
\begin{tikzpicture}[x=1cm,y=1cm]
\path[xl/stage=xlBlue]   (0,0.55)   rectangle (8.45,-0.55);
\path[xl/stage=xlOrange] (0,-0.67)  rectangle (8.45,-1.77);
\path[xl/stage=xlGreen]  (0,-1.89)  rectangle (8.45,-3.42);
\node[xl/lbl=xlBlue,   rotate=90] at (0.2,0)      {Plan};
\node[xl/lbl=xlOrange, rotate=90] at (0.2,-1.22)  {Run};
\node[xl/lbl=xlGreen,  rotate=90] at (0.2,-2.6)  {Score};
\xlnode{pkg}{(1.65,0)}{xl/data}{xlBlue}{xlcube}{Extension package}
\xlnode{static}{(4.4,0)}{xl/box}{xlBlue}{xlglass}{Static guidance\\{\tiny hosts, pages, rules}}
\xlnode{plan}{(7.15,0)}{xl/data}{xlBlue}{xllist}{Run plan}
\xlnode{sand}{(1.65,-1.22)}{xl/box}{xlOrange}{xlbrowser}{Sandbox\\{\tiny container, Chrome, DevTools}}
\xlnode{stim}{(7.15,-1.22)}{xl/box}{xlOrange}{xlcursor}{Stimuli\\{\tiny targets, bait, UI, idle}}
\xlnode{trace}{(1.65,-2.44)}{xl/data}{xlGreen}{xldoc}{Trace\\{\tiny saved to disk}}
\xlnode{det}{(4.4,-2.44)}{xl/box}{xlGreen}{xlfunnel}{Detectors\\{\tiny async attribution}}
\xlnode{out}{(7.15,-2.44)}{xl/data}{xlGreen}{xlgauge}{Score\\{\tiny with evidence}}
\draw[xl/arr] (pkg) -- (static);
\draw[xl/arr] (static) -- (plan);
\draw[xl/arr] (plan) -- (stim);
\draw[xl/arr] (pkg) -- (sand);
\draw[xl/arr] (stim) -- node[above, font=\tiny, text=xlInk, inner sep=1pt]{drive} (sand);
\draw[xl/arr] (sand) -- (trace);
\draw[xl/arr] (trace) -- (det);
\draw[xl/arr] (det) -- (out);
\draw[xl/arr, densely dotted] (trace.south) to[bend right=14] node[below, font=\tiny, text=xlInk, inner sep=0.5pt]{re-score offline} (det.south);
\end{tikzpicture}
\caption{Overview of the \sys{} pipeline}
\noindent\begin{minipage}{\linewidth}\footnotesize\itshape Note: Plan (\S\ref{sec:plan}) reads the manifest and scripts to extract target hosts, extension pages, and static network rules. Run (\S\ref{sec:run}) executes the extension in a fresh container under the stimuli and records a trace. Score (\S\ref{sec:score}) attributes each event to its origin and turns the saved trace into findings and a score. Static guidance only plans the run; the score can be recomputed offline.\end{minipage}
\label{fig:arch}
\end{figure}

%% file: tables/detectors.tex
\begin{table}[t]
\caption{Detectors and weights}
\label{tab:detectors}
\noindent\begin{minipage}{\linewidth}\footnotesize\itshape Note: Weight is the number of points a detector adds to the score when it fires; a range means that the weight grows with the strength of the evidence. The score is the sum over all detectors that fire, capped at 100. A score $\geq$40 is \flagged{}; 15--39 is \review{}.\end{minipage}\par\smallskip
\footnotesize
\begin{tabularx}{\columnwidth}{@{}lrX@{}}
\toprule
Detector & Weight & Condition \\
\midrule
\rowcolor[HTML]{EEEEEE}
\dname{credential\_exfil} & 80 & a honey credential leaves its site \\
\dname{token\_exfil} & 80 & a honey session token leaves its site \\
\rowcolor[HTML]{EEEEEE}
\dname{history\_exfil} & 50 & visited URLs are sent to a remote host \\
\dname{affiliate\_hijack} & 40 & navigation is rewritten through a referral link \\
\rowcolor[HTML]{EEEEEE}
\dname{undeclared\_domain\_contact} & 15--40 & a host absent from the manifest is contacted \\
\dname{local\_harvest} & 30 & honey values are copied into extension storage \\
\rowcolor[HTML]{EEEEEE}
\dname{security\_header\_stripping} & 25 & CSP or frame headers are removed (dynamic or static rules) \\
\dname{content\_exfil} & 25 & page content is sent to a remote host \\
\rowcolor[HTML]{EEEEEE}
\dname{server\_steered\_navigation} & 15--40 & a tab is navigated as told by a server reply \\
\dname{remote\_ui\_bridge} & 40 & remote content drives the extension UI \\
\rowcolor[HTML]{EEEEEE}
\dname{remote\_config\_driven} & 0--25 & a fetched configuration changes behaviour \\
\dname{beaconing} & 5--10 & periodic requests carry a persistent identifier \\
\rowcolor[HTML]{EEEEEE}
\dname{unsolicited\_tab} & 15& a tab opens without user action \\
\dname{script\_injection} & 15 & a script is injected into a page \\
\rowcolor[HTML]{EEEEEE}
\dname{page\_api\_hooking} & 15 & page APIs are overridden \\
\dname{page\_overlay} & 15 & an overlay is placed on a page \\
\rowcolor[HTML]{EEEEEE}
\dname{causes\_page\_hang} & 10 & a page stops responding \\
\bottomrule
\end{tabularx}
\end{table}

%% file: sections/04-datasets.tex
\section{Experiments}
\label{sec:setup}
\label{sec:datasets}

This section describes the data on which we evaluate \sys{} and the protocol under which we ran it.
We evaluate \sys{} on seven sets of real extensions, four labelled malicious
and three drawn from the Chrome Web Store.
Table~\ref{tab:datasets} summarises our sets.
All extensions are MV3, and no set overlaps with the extensions we used to
develop \cfg{Core}, the main configuration of \sys{} (\S\ref{sec:configs}).
The four malicious sets differ in where the label comes from and in how close
the analysed version is to the reported one.
The first two, \emph{Public-List Set 1} and \emph{Public-List Set 2}, contain 63 and 100
extensions labelled by MalExt Sentry~\cite{sentry}, a public list of
extensions removed from the Chrome Web Store ``for containing malware, policy
violation, or bundling unwanted software''.
Sentry assigns each ID one of three tiers, Malware, Adware, or Search
Hijacking; the list is updated automatically and warns that false positives
may occur.
The third, the \emph{removed set}, contains 33 extensions that Google removed
for malware and that a security vendor reported, and we analyse the last
version archived before removal.
The fourth, the \emph{vendor set}, contains 33 further extensions from 13
campaigns in vendor reports, at the latest archived version.
We built the vendor set after the audit in \S\ref{sec:rq3} to test the blind
spots we closed, and 25 of its extensions share a campaign with the removed
set.
Before running the removed and vendor sets, one reader classified each
package by static reading into three classes: \emph{malicious code visible}
(the reported logic is packaged), \emph{server-driven} (the package
fetches configuration or content and acts on it), and \emph{nothing
suspicious found}.
The class describes the package, not the run, and was not used to select
samples.

The three benign sets come from the Chrome Web Store.
The \emph{popular set} is a random sample of 192 established extensions with
at least 100{,}000 users and a rating of at least 4.0, collected in October
2026, which we treat as benign.
The \emph{random sample} contains 197 MV3 extensions drawn uniformly from the
store's sitemap; it has no ground truth, so we read its flags as review cost.
Finally, the \emph{most-installed set} contains the 14 most-installed
extensions in the store.
Together, the sets serve distinct roles: the two public-list sets test detection
against aggregator labels, the removed set against removals for malware, and
the vendor set the blind spots we closed, while the popular set and the random
sample measure the review cost on benign and unlabelled extensions, and the
most-installed set checks the most widely used ones.

\input{tables/datasets}

\label{sec:sealed}%
To keep the evaluation from being tuned to its own test data, every test set
followed a sealed protocol.
For each set, we wrote the selection criteria before downloading any package
and the analysis plan before running any extension, and committed both to
version control; results stayed sealed until the plan was frozen.
For the vendor set, we also froze the code under a tag before the first run
and hashed the results file both before and after its numbers were filled
in.
Any later change to a plan was recorded as an amendment, with its reason,
before unsealing: two for Public-List Set 2, one for the removed set,
and two for the vendor set, all of which are included in the artifact.
We report the primary analysis of each plan and mark other views as
exploratory.
Each extension runs once per configuration, in a fresh container with the
sandbox and stimuli of \S\ref{sec:run}, and every trace is kept so that
scores can be recomputed.
Throughout, we report proportions with Wilson 95\% confidence intervals
(CI), paired comparisons between configurations with exact McNemar tests,
and inter-rater agreement with Cohen's $\kappa$.

%% file: tables/datasets.tex
\begin{table}[t]
\caption{Datasets used in our evaluation}
\label{tab:datasets}
\noindent\begin{minipage}{\linewidth}\footnotesize\itshape Note: Public-List Set 1 and 2 are disjoint samples of MalExt Sentry, a public aggregator list of extensions removed from the store; Removed: removed by Google for malware and reported by a vendor; Vendor: named in vendor campaign reports. No set overlaps with the development data of \cfg{Core}. Artifact codes: H, H2, H3, H4, POP, RAND, TOP.\end{minipage}\par\smallskip
\footnotesize\setlength{\tabcolsep}{3.5pt}%
\setlength{\aboverulesep}{0pt}\setlength{\belowrulesep}{0pt}%
\renewcommand{\arraystretch}{1.15}%
\begin{tabularx}{\columnwidth}{@{}l!{\color{gray!45}\vrule}l >{\raggedright\arraybackslash}X r!{\color{gray!45}\vrule}r@{}}
\toprule
Group & Set & Label source and version & \#Samples & Total \\
\midrule
\rowcolor[HTML]{EEEEEE}
 & Public-List Set 1 & Sentry ID list (Malware 10, Adware 29, Search Hijacking 24) & 63 & \\
 & Public-List Set 2 & Sentry ID list (Malware 8, Adware 56, Search Hijacking 36) & 100 & \\
\rowcolor[HTML]{EEEEEE}
 & Removed & removed for malware + vendor report; last archived version & 33 & \\
\multirow{-7}{*}{Malicious} & Vendor & vendor report; latest archived version & 33 & \multirow{-7}{*}{229} \\
\midrule
\rowcolor[HTML]{EEEEEE}
 & Popular  & store, $\geq$100k users, rating $\geq$4.0; random sample & 192 & \\
 & Random & uniform random store sample (no ground truth) & 197 & \\
\rowcolor[HTML]{EEEEEE}
\multirow{-5}{*}{Benign} & Most-installed & most-installed store extensions & 14 & \multirow{-5}{*}{403} \\
\bottomrule
\end{tabularx}
\end{table}

%% file: sections/06-results.tex
\input{sections/06a-rq1-detection}
\input{sections/06b-rq2-review}
\input{sections/06c-rq3-meaning}

%% file: sections/06a-rq1-detection.tex
\section{RQ1: Detection Effectiveness Across Datasets and Configurations}
\label{sec:rq1}

We first evaluate how many labelled malicious extensions \sys{} detects across different ground-truth sources and system configurations. Table~\ref{tab:detection} summarises the detection counts: rates are low on aggregator-labelled sets, substantially higher on extensions removed by Google for malware, and highest when the analysed package explicitly contains the reported malicious logic.

We compare three configurations of \sys{} that share the sandbox and stimuli of \S\ref{sec:run} but differ in what they stimulate and record.
\label{sec:configs}%
\cfg{Base} uses only the installation, consent, and honeypot stimuli, together with the core exfiltration and navigation detectors; it approximates a generic sandbox that loads an extension and visits test pages.
\cfg{Core} adds the target-host pages, the authenticated bait, the extension interface, the idle observation, and the static guidance of \S\ref{sec:plan}, as well as the server-steering, overlay, header, and token detectors.
Its header detector reads only the network rules that an extension adds at run time, so a rule set that ships statically in the package is planned for but not scored.
\cfg{Full} adds five coverage sensors that close the blind spots found in \S\ref{sec:rq3}: WebSocket capture, the static network rules of the package, sign-in to the extension's own login form, bait pages for every target host, and the new-tab page (\S\ref{sec:rq1-full}).
On Public-List Set 1, we also ran intermediate configurations that add longer observation, more stimuli, and static guidance one at a time, to see which of them changes detection.

\input{tables/detection}

\subsection{Performance on Aggregator-Labelled Datasets}
On extensions labelled by Sentry, detection remains low across every configuration. \cfg{Base} flags none of the 63 extensions in Public-List Set 1 and one of 100 in Public-List Set 2; adding longer observation windows, additional stimuli, or static guidance individually yields no further detections in Public-List Set 1. \cfg{Core} flags six of 63 and five of 100 extensions (5.0\%, 95\% CI 2.2--11.2). Our audit later found an attribution error in the page-overlay detector (\S\ref{sec:rq3}), which we fixed before unsealing Public-List Set 2; we therefore report results both with and without the fix. After the correction, these counts drop to two and three (3.0\%, 95\% CI 1.0--8.5), respectively. Even among the 77 extensions in Public-List Set 2 whose archived package matches the exact hash listed by Sentry, \cfg{Core} flags only one, and no extension in the Search Hijacking tier is flagged under any configuration. On the Malware and Adware tiers of Public-List Set 2, \cfg{Core} increases detection from one of 64 to five of 64, though this difference is not statistically significant (McNemar $p=0.125$).

These low detection rates do not indicate that the extensions were dormant during execution. \cfg{Core} assigns a score of at least 15 to 48 of the 63 extensions in Public-List Set 1 and 65 of the 100 in Public-List Set 2: these extensions contact external servers, open tabs, or inject scripts, but do not cross the \flagged{} threshold for reasons detailed in Section~\ref{sec:rq3}. Overall runtime activity also correlates with label specificity. Extensions contacted a host outside the Chrome Web Store in 37.0\% of runs on Public-List Set 2, compared with 57.6\% on the removed set and 66.7\% on the vendor set, suggesting that more specific threat labels correspond to more active analysed packages.

\subsection{Detection on Extensions Removed for Malware}
Detection rises markedly on extensions that Google removed from the Chrome Web Store for malware. On the removed set, \cfg{Core} (with corrected attribution) flags ten of 33 extensions (30.3\%, 95\% CI 17.4--47.3), compared with seven for \cfg{Base}. This performance difference is driven by package composition. Among the 16 packages containing visible malicious code, \cfg{Core} flags nine (56.2\%, 95\% CI 33.2--76.9), whereas it flags one of the eight server-driven packages and none of the nine packages in which manual inspection found no suspicious logic (six of which are minimal VPN stubs). The nine flagged extensions span three distinct behavioural families, each detected completely: stripping Content Security Policy headers via dynamic network rules, exfiltrating visited URLs to a backend server, and transmitting tab URLs to a remote endpoint that returns redirect instructions. \cfg{Core} accounts for three additional detections over \cfg{Base}, all triggered by the header-stripping detector ($p=0.25$). Because these extensions were previously published on the Chrome Web Store, our retrospective evaluation suggests that \sys{} could have observed and flagged the explicit malicious logic in more than half of such packages while they were still available.

\subsection{Closing Channel Gaps with Targeted Coverage Sensors}
\label{sec:rq1-full}
The removed-set misses involving visible malicious code point to concrete instrumentation gaps (\S\ref{sec:rq3}): five extensions receive commands over WebSockets, two bundle declarative static rules that strip security headers, and one activates only after user sign-in. The coverage sensors introduced in \cfg{Full} directly target these channels. We designed these sensors on the removed set and evaluate them only on the vendor set. On the removed set, \cfg{Full} increases detections from ten to 12 and adds one \review{}, while leaving scores unchanged across 44 benign development extensions (the most-installed set and 30 extensions of the random sample); because these extensions count as development data for \cfg{Full}, we evaluate the benign sets only under \cfg{Core} (\S\ref{sec:rq2}). To check that the sensors change nothing else, we re-scored the saved traces with the five sensors disabled: \cfg{Full} then reproduces the existing scores on all 66 runs of the removed set and all 200 runs of Public-List Set 2.

To assess generalisation, we evaluated \cfg{Full} on the held-out vendor set, where \cfg{Core} flags nine of 33 extensions (27.3\%, 95\% CI 15.1--44.2) and \cfg{Full} flags 12 (36.4\%, 95\% CI 22.2--53.4); three extensions move up in classification and none moves down ($p=0.25$, reflecting limited statistical power at $n=33$). All three gains and one additional \review{} occur in packages with visible malicious code, where \cfg{Full} detects nine of 12 compared with six of 12 for \cfg{Core}. Specifically, two flags and the new \review{} stem from static network rules that strip security headers, while the third stems from an identifier transmitted over a WebSocket to an undeclared host. Detection counts remain unchanged on server-driven packages (two of 12) and packages without visible suspicious code (one of nine). Notably, two of the three gains occur among the eight extensions whose campaigns do not appear in the removed set, indicating that the sensors generalise beyond the specific families used during design, albeit on a small subset. Because the sign-in stimulus did not trigger an actual login on the vendor set, that dataset provides no empirical evidence regarding sign-in coverage.

\subsection{Contribution of Execution Phases and Stimuli}
Finally, we examined which runtime stimuli drive detection by identifying the execution phase in which each flagged extension in the removed and vendor sets crossed the threshold score of 40. Under \cfg{Core}, the 19 flagged extensions are distributed across all phases: five trigger at initial load, two during the consent step, seven on honeypot pages, and five on pages belonging to sites specifically targeted by the extension. No single execution phase dominates, and targeted site visits—which generic test harnesses omit—prove decisive for roughly one quarter of all detections.

\takeaway{XtLens flags about 3\% of aggregator-labelled extensions but nine of 16 removed extensions with visible malicious code, and nine of 12 such extensions on a held-out set once the coverage sensors are added. Detection depends on whether the package contains the malicious logic; targeted detectors and channel coverage, not more generic stimuli, drive it.}

%% file: tables/detection.tex
\begin{table}[t]
\caption{Flagged extensions (score $\geq$40) on the malicious sets}
\label{tab:detection}
\noindent\begin{minipage}{\linewidth}\footnotesize\itshape Note: \cfg{Base}: generic sandbox; \cfg{Core}: adds target-aware stimuli and detectors; \cfg{Full}: adds five coverage sensors. \emph{hash match}: archived package matches the hash listed by Sentry; \emph{code visible}, \emph{server-driven}, \emph{nothing found}: static class of the package (\S\ref{sec:setup}). Parentheses: corrected attribution (\S\ref{sec:rq3}). $\geq$15: score of at least 15 under \cfg{Core}. --: not run.\end{minipage}\par\smallskip
\footnotesize\setlength{\tabcolsep}{4.5pt}%
\setlength{\aboverulesep}{0pt}\setlength{\belowrulesep}{0pt}%
\renewcommand{\arraystretch}{1.1}%
\begin{tabular}{@{}l!{\color{gray!45}\vrule}lrrrrr@{}}
\toprule
Set & Subset & \#Samples & \cfg{Base} & \cfg{Core} & \cfg{Full} & Score $\geq$15 \\
\midrule
\rowcolor[HTML]{EEEEEE}
Public-List Set 1 & all & 63  & 0 & 6 (2)  & -- & 48 \\
 & all & 100 & 1 & 5 (3)  & -- & 65 \\
\multirow{-2}{*}{Public-List Set 2} & hash match & 77 & 1 & 1 & -- & -- \\
\rowcolor[HTML]{EEEEEE}
 & all & 33  & 7 & 11 (10) & \emph{12}$^\dagger$ & 27 \\
\rowcolor[HTML]{EEEEEE}
 & code visible & 16 & 6 & 9 (9) & -- & -- \\
\rowcolor[HTML]{EEEEEE}
 & server-driven & 8 & 1 & 2 (1) & -- & -- \\
\rowcolor[HTML]{EEEEEE}
\multirow{-4}{*}{Removed} & nothing found & 9 & 0 & 0 (0) & -- & -- \\
 & all & 33 & -- & 9 & 12 & 27 \\
 & code visible & 12 & -- & 6 & 9 & 10 \\
 & server-driven & 12 & -- & 2 & 2 & 10 \\
\multirow{-4}{*}{Vendor} & nothing found & 9 & -- & 1 & 1 & 7 \\
\bottomrule
\end{tabular}

\smallskip
\footnotesize $^\dagger$Development set for \cfg{Full}; not an evaluation.
\end{table}

%% file: sections/06b-rq2-review.tex
\section{RQ2: False-Positive Rates and Analyst Review Burden}
\label{sec:rq2}

Detection is operationally viable only if the review burden on benign extensions remains low. We therefore evaluate how frequently \sys{} flags or recommends review for benign extensions, using the counts under \cfg{Core} reported in Table~\ref{tab:benign}.

\input{tables/benign}

\subsection{Flag and Review Rates on Benign Datasets}
Across the combined popular and random samples, \cfg{Core} flags 32 of 389 extensions (8.2\%, 95\% CI 5.9--11.4), or 30 (7.7\%) after the attribution correction, though this rate varies sharply by dataset. On the random store sample, \cfg{Core} flags only three of 197 extensions (1.5\%, 95\% CI 0.5--4.4), whereas on established extensions with large user bases it flags 29 of 192 (15.1\%, 95\% CI 10.7--20.9). The \review{} tier (a score of at least 15) is considerably broader: it is reached by 12\% of the random sample and 55\% of the popular set, compared with 65--82\% of the malicious sets, because a single weak signal, such as one unsolicited tab or one undeclared domain, is sufficient to cross this threshold. Accordingly, we rely solely on \flagged{} for binary decisions and treat \review{} as a prioritised triage queue.

For an analyst, these rates translate into a manageable workload. In the random sample, 24 of 197 extensions (12.2\%, 95\% CI 8.3--17.5) reach a score of at least 15 (including the three flagged extensions). Extrapolated per 1{,}000 store extensions, \sys{} would flag approximately 15 extensions (95\% CI 5--44) and queue roughly 105 additional extensions for review. Because every alert includes the exact network request, triggering stimulus, and originating code location, a reviewer can typically confirm or dismiss a flag directly from the recorded evidence without re-executing the extension.

\subsection{Root Causes of Benign False Positives}
To understand what populates the triage queue, we examined the triggers behind benign flags. Our flag audit (\S\ref{sec:rq3}) identifies three primary causes, none of which stem from attribution errors once the correction is applied:
\begin{itemize}
    \item \dname{undeclared\_domain\_contact} triggers on hosts owned by the extension vendor, such as a homepage or installation page, because the manifest does not explicitly list them.
    \item \dname{history\_exfil} triggers on legitimate features that transmit visited URLs by design, such as URL-reputation checks.
    \item The remote-configuration and beaconing detectors trigger on routine configuration fetches and telemetry analytics; neither detector was judged accurate in our audit.
\end{itemize}

These same patterns appear among the 14 most-installed extensions, of which \cfg{Core} flags four and recommends review for two more. Two of those flags arise from detectors firing on intended functionality, specifically a URL-reputation lookup and a diagnostic logger that both transmit visited URLs to the vendor (\S\ref{sec:rq3}), while the other two result from false triggers of the server-steering and remote-configuration detectors. Ten of these 14 extensions act as companions to installed desktop software, communicating with a local application and vendor services by design. We omit the names of the flagged extensions.

\subsection{Base-Rate Implications for Precision}
These benign flag rates establish practical upper bounds on expected precision during deployment. Assuming 5\% of extensions submitted for review are malicious and \cfg{Core} detects them at the rate observed on Public-List Set 2, treating the random-sample flag rate as the false-positive rate yields a precision of only 9--15\% among flagged extensions; using the aggregate benign rate across all 389 extensions reduces precision to 2--3\%. A flag should therefore serve as a triage trigger for human inspection rather than an automated verdict.

\subsection{Score Discrimination, Weight Sensitivity, and Sensor Overhead}
Because detector weights were assigned manually, we conducted an exploratory sensitivity analysis to measure how strongly results depend on weight calibration (Table~\ref{tab:sensitivity}). Overall, the scoring model separates visible malicious code from benign extensions: across the 28 packages with visible malicious logic in the removed and vendor sets, the \cfg{Core} score achieves an area under the ROC curve (AUC) of 0.86 (95\% CI 0.78--0.94) against the random sample and 0.71 (95\% CI 0.60--0.82) against the popular set. Higher thresholds also improve specificity: raising the threshold from 30 to 60 retains eight of 12 flagged extensions in the removed set while reducing benign flags to one of five in the random sample and 14 of 59 in the popular set.

Nevertheless, many flags lie near the decision boundary. Scaling all weights by 0.75 halves \cfg{Full} flags on the vendor set (from 12 to six) and reduces flags on the popular set from 27 to 17, whereas scaling weights by 1.25 increases popular-set flags to 36. Leave-one-out detector ablations further clarify which components drive separation. Removing \dname{security\_header\_stripping} reduces \cfg{Full} flags on the vendor set from 12 to seven while leaving the popular set unchanged; conversely, removing \dname{undeclared\_domain\_contact} lowers popular-set flags from 27 to 16 but also reduces vendor-set flags from 12 to eight. Thus, \dname{security\_header\_stripping} is highly specific to malicious packages, whereas \dname{undeclared\_domain\_contact} is both the leading source of benign flags and a contributor to malicious detections—underscoring the value of recognising vendor-owned domains (\S\ref{sec:discussion}).

\input{tables/sensitivity}

\takeaway{XtLens flags 1.5\% of a random store sample and 15.1\% of popular extensions, and suggests review for 12\% and 55\% of them. At a 5\% malware base rate, precision is only 9--15\%, so the score should prioritise analyst review rather than make automated decisions.}

%% file: tables/benign.tex
\begin{table}[t]
\caption{Benign sets under \cfg{Core}}
\label{tab:benign}
\noindent\begin{minipage}{\linewidth}\footnotesize\itshape Note: \flagged{}: score $\geq$40; Percentage: share of the set flagged; $\geq$15: \flagged{} or \review{}. Parentheses: corrected attribution, which leaves $\geq$15 unchanged.\end{minipage}\par\smallskip
\small
\begin{tabular}{@{}lrrrr@{}}
\toprule
Set & \#Samples & \flagged{} & Percentage & Score $\geq$15 \\
\midrule
\rowcolor[HTML]{EEEEEE}
Popular  & 192 & 29 (27) & 15.1 & 106 \\
Random & 197 & 3 (3)   & 1.5  & 24 \\
\rowcolor[HTML]{EEEEEE}
Most-installed & 14 & 4 & 28.6 & 6 \\
\bottomrule
\end{tabular}
\end{table}

%% file: tables/sensitivity.tex
\begin{table}[t]
\caption{Sensitivity of flag counts to the threshold and the weights}
\label{tab:sensitivity}
\noindent\begin{minipage}{\linewidth}\footnotesize\itshape Note: Exploratory analysis, not part of the analysis plan fixed before the runs. Left: extensions scoring at or above each threshold (default 40). Right: \flagged{} at threshold 40 when all weights are scaled.\end{minipage}\par\smallskip
\footnotesize\setlength{\tabcolsep}{3pt}
\begin{tabular}{@{}lrrrrrrr@{}}
\toprule
Set & \#Samples & $\geq$30 & $\geq$40 & $\geq$50 & $\geq$60 & $\times$0.75 & $\times$1.25 \\
\midrule
\rowcolor[HTML]{EEEEEE}
Removed, \cfg{Core} & 33  & 12 & 10 & 9  & 8  & 9  & 10 \\
Vendor, \cfg{Core} & 33  & 13 & 9  & 5  & 5  & 5  & 10 \\
\rowcolor[HTML]{EEEEEE}
Vendor, \cfg{Full} & 33  & 15 & 12 & 6  & 5  & 6  & 13 \\
Popular, \cfg{Core} & 192 & 59 & 27 & 18 & 14 & 17 & 36 \\
\rowcolor[HTML]{EEEEEE}
Random, \cfg{Core} & 197 & 5 & 3 & 2 & 1 & 2 & 3 \\
\bottomrule
\end{tabular}
\end{table}

%% file: sections/06c-rq3-meaning.tex
\section{RQ3: Qualitative Audit of Flags and Misses}
\label{sec:rq3}

Aggregate detection counts do not explain what individual alerts or misses signify. We therefore conducted two manual audits, one of the misses and one of the flags, to determine the underlying causes of false negatives and false positives. Table~\ref{tab:audit} summarises both audits: misses on aggregator labels stem predominantly from label granularity issues, misses on removed malware reflect instrumentation channel gaps, and flags on benign extensions largely correspond to legitimate, disclosed functionality.

\label{sec:audits}%
In both audits, two raters independently read each package and its trace and assigned a category, and an author adjudicated their disagreements using the evidence that the raters cited.
The raters were two independent sessions of a large language model (Claude Opus), each with direct access to the package, the trace, and a written protocol that defines every category.
Their labels are therefore audit annotations under a fixed protocol, not independent ground truth (\S\ref{sec:threats}); both protocols and all labels are in the artifact.

\input{tables/audit}

\subsection{Misses on Aggregator-Labelled Extensions}
For the miss audit, we sampled 20 of the 57 extensions of Public-List Set 1 that \cfg{Core} did not flag before the attribution correction, including all five misses in the Malware tier; the audit characterises this sample and does not estimate rates for the whole set.
The raters assigned each extension one cause: (a) dormant or server-dependent code; (b) behaviour in the trace but not scored; (c) stimulus did not reach the behaviour; (d1) no malicious code in this version; (d2) policy violation or adware, not malware, following the SNE definitions of Hsu et al.~\cite{hsu2024cws}; or (e) undetermined.
Causes (b) and (c) are failures of \sys{}, whereas (d1) and (d2) concern the label, so the audit separates the two directly.

Among the 20 sampled misses from Public-List Set 1, raters agreed on the specific cause in 17 cases (85\%, $\kappa=0.52$, where $\kappa$ is depressed by class skew because a single cause dominates) and achieved 100\% agreement (20 of 20) on whether the miss represented a sandbox failure (causes b and c) versus a non-sandbox cause. For 19 of the 20 extensions, the analysed package contained no malware logic that any runtime stimulus could have triggered: 15 exhibited only policy-level behaviour, and four contained no malicious code at all.

Specifically, all eight Adware and all seven Search Hijacking extensions displayed policy-level behaviour, such as altering the default search provider, injecting advertisements, or opening vendor-owned pages. These behaviours align with the policy-violation category defined by Hsu et al.~\cite{hsu2024cws} rather than malware. Even four of the five misses in the Malware tier contained no malicious code: three share a single game template that requests no permissions and renders an operator advertising banner solely within its own extension page (which raters split on as a policy issue and we adjudicated as clean, d1, while noting the undisclosed advertising). The sole remaining miss stemmed from a coverage gap in \sys{}, namely a declarative static rule set stripping security headers that \cfg{Core} did not inspect. Notably, no miss in this sample resulted from an insufficient runtime stimulus.

\subsection{Misses on Confirmed Malware Packages}
Misses on the removed set exhibit a markedly different pattern because those packages frequently contain the reported malicious logic. Seven packages with visible malicious code were missed under \cfg{Core}:
\begin{itemize}
    \item Five belong to a single family that receives commands over a WebSocket; because \cfg{Core} did not record WebSocket frames, it could not distinguish an inactive server from an unobserved channel.
    \item One transmits the user's identity only after authentication, which our initial interface stimulus bypassed.
    \item One opens a fixed external URL upon installation, which appeared in the trace but scored only 30.
\end{itemize}
Additionally, two of these packages (including one from the WebSocket family) ship declarative static network rules that strip Content Security Policy headers, matching the instrumentation gap observed in Public-List Set 1. These blind spots are addressed by \cfg{Full} (\S\ref{sec:rq1}).

On the held-out vendor set, \cfg{Full} still missed three packages containing visible malicious code, each scoring 15 or 25 for a distinct reason: in the first, a packaged server-controlled relay remained dormant during execution, leaving only a static rule stripping Content Security Policy headers; in the second, the static rule set exceeded our recording cap, truncating header operations before reaching the malicious rule; and in the third, the packaged tab-redirect logic did not trigger a flagged behaviour during the run.

\subsection{Audit of Flagged Malicious and Benign Extensions}
For the flag audit, we sampled 24 extensions flagged by \cfg{Core}: all six from Public-List Set 1 and 18 from the popular set and the random sample.
To keep the raters from guessing the expected answer, each extension was renamed to an anonymous code, its timestamps were made relative, and harness metadata that could reveal its set was removed.
The raters judged each extension as MALWARE, POLICY, BENIGN-OK, or UNSURE, and judged each detector that fired as correct or not; they also reviewed the six most-installed extensions with a score of at least 15.

Flags on Public-List Set 1 rarely corresponded to confirmed malware. Neither rater classified any of the six flagged extensions as MALWARE: three were adjudicated as POLICY and three as BENIGN-OK. Four of the six were flagged solely by the page-overlay detector, and both raters identified all four as attribution errors triggered when an extension opened a legitimate page at installation whose URL matched a page subsequently served by our test harness. We consequently refined our attribution logic to credit a document to an extension only when evidence confirms the extension created it (\S\ref{sec:score}), reducing flagged counts across every dataset (Tables~\ref{tab:detection} and~\ref{tab:benign}) while leaving \review{} counts unchanged.

Conversely, auditing 18 flagged extensions from the benign datasets uncovered one extension judged as MALWARE by both raters. This extension transmits the URL, page title, referrer, and a persistent identifier for every visited page to the vendor's server. Whether such collection constitutes spyware or disclosed analytics depends on user-facing disclosures: its privacy policy references only code snippets and a random session identifier while explicitly stating that collected data is never linked to browsing histories, and its store listing declares handling of website content rather than web history. At the time of writing, the extension remains listed on the Chrome Web Store with approximately 300{,}000 users; we analysed an earlier version and reported our findings to the store.

Among the remaining 17 audited benign extensions, adjudication classified 15 as BENIGN-OK and two as POLICY. Of the two policy cases, one intercepts page requests across all sites for a remotely configured scraper (though no scraped data was exfiltrated during our run), and the other transmits full URLs of visited pages, including AI chat sessions and social networks, to a third-party analytics endpoint. The 15 BENIGN-OK flags resulted primarily from connections to vendor-owned domains or features that transmit the active page to the vendor's own service. Similarly, all six most-installed extensions scoring at least 15 were judged BENIGN-OK, with runtime actions matching their store descriptions. Together, these cases illustrate that identical technical behaviours appear in both malicious and benign extensions: a URL-reputation tool sends visited URLs to its vendor in accordance with its store disclosure, whereas spyware performs the same action covertly. Runtime traces capture the capability, whereas disclosure, destination ownership, and user expectation distinguish intent.

\subsection{Detector Precision and Rater Agreement}
To assess detector reliability, Table~\ref{tab:detcorrect} reports how frequently each detector's firings across the 24 audited extensions were judged accurate.
\input{tables/detcorrect}
Rater~1 judged 53 of 68 detector firings accurate, whereas the remote-configuration detector (none of four), the page-overlay detector (none of four), and the beaconing detector (none of three) produced no accurate alerts. Raters disagreed on 21 of 68 firings ($\kappa=0.40$), with 18 of those disagreements involving \dname{undeclared\_domain\_contact} firing on vendor-owned infrastructure such as homepages or installation pages: one rater scored these as valid undeclared contacts, while the other treated them as benign under our protocol. Excluding this detector, raters agreed on 47 of 50 firings. This divergence underscores that \sys{} lacks an explicit model of vendor-owned domains (\S\ref{sec:discussion}).

\subsection{Role of Sandbox Evasion}
Finally, no audited miss was attributable to an extension detecting and evading the analysis environment. This finding aligns with an earlier pilot study in which we manually dissected 30 malicious development extensions: only one inspected whether developer tools were open, and none of the ten extensions reloaded under a modified extension ID altered its runtime behaviour. By comparison, roughly 14\% of Android malware suppresses activity when evasion checks remain unmitigated~\cite{ruggia2024evasive}. Although we did not systematically probe anti-analysis checks, malicious logic in our datasets was either absent from the packaged code or gated by a remote server, leaving little client-side logic to conceal and making sandbox evasion a minor factor in this domain.

\takeaway{Misses on aggregator labels are mostly label problems: 19 of 20 audited misses contain no malware logic (15 policy-level, four with no malicious code). Misses on removed malware come from blind spots of the analysis, such as WebSockets and static rules, not from sandbox evasion. Flags rarely mark malware (none of six aggregator flags, one of 18 benign flags) and mostly reflect legitimate features.}

%% file: tables/audit.tex
\begin{table}[t]
\caption{Results of the miss and flag audits}
\label{tab:audit}
\noindent\begin{minipage}{\linewidth}\footnotesize\itshape Note: Each audited extension receives one category; counts are after an author adjudicated the two raters (language-model sessions). Rater agreement: 85\% ($\kappa=0.52$) on the miss audit, and 20 of 20 on whether a miss is a failure of \sys{}; 79\% ($\kappa=0.50$) on the flag audit. All four page-overlay flags were misattributed, and rater~1 judged 53 of 68 detector firings correct (Table~\ref{tab:detcorrect}). --: not audited.\end{minipage}\par\smallskip
\footnotesize\setlength{\tabcolsep}{3.5pt}%
\setlength{\aboverulesep}{0pt}\setlength{\belowrulesep}{0pt}%
\renewcommand{\arraystretch}{1.15}%
\begin{tabularx}{\columnwidth}{@{}l!{\color{gray!45}\vrule}>{\raggedright\arraybackslash}X r r@{}}
\toprule
Audit & Category & Public-List Set 1 & Benign sets \\
\midrule
\rowcolor[HTML]{EEEEEE}
 & No malicious code in this version & 4 & -- \\
 & Policy violation, not malware & 15 & -- \\
\rowcolor[HTML]{EEEEEE}
 & Seen in the trace but not scored & 1 & -- \\
 & Dormant or server-dependent code & 0 & -- \\
\rowcolor[HTML]{EEEEEE}
 & Stimulus did not reach the behaviour & 0 & -- \\
\multirow{-6}{*}{\shortstack[l]{Miss audit\\(20 misses)}} & Undetermined & 0 & -- \\
\midrule
\rowcolor[HTML]{EEEEEE}
 & Malware & 0 & 1 \\
 & Policy violation & 3 & 2 \\
\rowcolor[HTML]{EEEEEE}
\multirow{-3}{*}{\shortstack[l]{Flag audit\\(24 flags)}} & Benign in context & 3 & 15 \\
\bottomrule
\end{tabularx}
\end{table}

%% file: tables/detcorrect.tex
\begin{table}[t]
\caption{Detector firings judged correct by rater~1 on the 24 audited flagged extensions}
\label{tab:detcorrect}
\noindent\begin{minipage}{\linewidth}\footnotesize\itshape Note: Each row is one detector of Table~\ref{tab:detectors}. Correct: firings judged correct against the package and trace; Fired: all firings.\end{minipage}\par\smallskip
\small
\begin{tabular}{@{}lrr@{}}
\toprule
Detector & Correct & Fired \\
\midrule
\rowcolor[HTML]{EEEEEE}
\dname{remote\_config\_driven} & 0 & 4 \\
\dname{page\_overlay} (before correction) & 0 & 4 \\
\rowcolor[HTML]{EEEEEE}
\dname{beaconing} & 0 & 3 \\
\dname{local\_harvest} & 0 & 1 \\
\rowcolor[HTML]{EEEEEE}
\dname{affiliate\_hijack} & 0 & 1 \\
\dname{remote\_ui\_bridge} & 1 & 1 \\
\rowcolor[HTML]{EEEEEE}
Other detectors & 52 & 54 \\
\midrule
All & 53 & 68 \\
\bottomrule
\end{tabular}
\end{table}

%% file: sections/07-discussion.tex
\section{Discussion and Recommendations}
\label{sec:discussion}

Our empirical findings carry direct implications for how extension threat intelligence is published, how dynamic analysis is engineered and scored, and how runtime instrumentation should be deployed in practice. We first examine the underlying analytical trade-offs observed in our study and then synthesise concrete recommendations for stakeholders.

\subsection{Discussion}

\paragraph{Capability Versus Intent in Behavioural Scoring.}
Even when accurate ground-truth labels are available, dynamic analysis observes technical capability rather than user-facing intent. Transmitting visited URLs to a remote endpoint is central to both a legitimate URL-reputation service and spyware; instrumentation captures the network capability, whereas intent depends on disclosure, destination ownership, and user expectation. Contextual scoring can help by assigning lower weight to actions declared in the store listing and privacy policy when the destination belongs to the extension's vendor. However, every contextual signal remains under the developer's control: a malicious extension can declare a plausible benign feature, and the vendor's domain is itself the attacker's domain. Context can therefore lower triage priority, but it cannot safely suppress a flag altogether. Currently, \sys{} lacks even a representation of the vendor's primary domain, which accounts for most rater disagreements in our flag audit.

\paragraph{Server-Driven Logic Under Manifest V3.}
Contextual evaluation is further complicated because remote servers control substantial runtime logic. Although MV3 prohibits remotely hosted code, it permits remotely hosted \emph{data}, and in our dataset, remote endpoints frequently dictate which pages to redirect, which headers to strip, and when to trigger payloads. Because a single execution observes only one server response, catching server-steered extensions requires either longitudinal re-execution over time or direct detection of the steering pattern itself, which is the goal of our server-steering detectors despite occasional false positives on benign extensions.

\paragraph{Why Static LLM Code Review Cannot Replace Dynamic Observation.}
A natural question is whether a large language model reading extension source code directly could replace runtime instrumentation. While an LLM can summarise what packaged code appears capable of doing, it cannot observe server-driven logic absent from the bundle. Moreover, heavily minified files exceed what models inspect reliably, model judgements vary across runs and remain vulnerable to prompt injection via planted code comments, and direct code reading produces no verifiable runtime artifact for independent audit. Consequently, language models are effective only in a supporting role, evaluating structured runtime evidence recorded by \sys{} under a fixed protocol.

\subsection{Recommendations}

\paragraph{For Threat-Intelligence Publishers and Benchmark Authors.}
Threat-intelligence lists should specify both the exact extension version and the reason for removal. Most of our misses on aggregator labels contain no malicious logic in the analysed version, and version mismatch alone does not account for this gap: among the 77 packages in Public-List Set 2 whose hash matches the one listed by Sentry, \cfg{Core} flagged only one, and in our manual audit, 15 of 20 misses were policy violations or adware rather than malware. An ID-level label indicates only that some version of an extension was once deemed harmful by some party, potentially for a non-malware policy infraction; evaluations treating such labels as ground truth therefore measure label noise alongside detector performance. We recommend that public lists publish, for each entry, the reported version and package hash, the removal category (malware versus policy violation), and the originating report, and that benchmark evaluations report results separately by label source rather than pooling heterogeneous datasets.

\paragraph{For Dynamic Analyser Developers.}
Our misses on confirmed malware stemmed from unobserved execution channels rather than sophisticated sandbox evasion. WebSockets, declarative static rule files, login forms, and the new-tab page each concealed behaviour plainly present in the package; once identified, each coverage gap was inexpensive to instrument and measurably improved detection on an unseen evaluation set. We recommend two design practices for analyser builders. First, analysers should explicitly report which channels and surfaces were exercised during a run so analysts can distinguish genuine inactivity (``no behaviour'') from blind spots (``no sensor''). Second, because instrumentation limits directly affect recall, as demonstrated when a cap on recorded header operations hid a malicious rule in our runs, every truncation threshold should be surfaced explicitly in the analysis output.

\paragraph{For Browser Store Operators and Enterprise Security Teams.}
Deployment strategies should match operational workflows. For browser extension stores, dynamic analysis such as \sys{} is best deployed as a differential check on updates to popular extensions, where a version-over-version shift in observed behaviour serves as a high-precision signal. For enterprise security analysts vetting a narrow allow-list, the underlying forensic artifacts matter more than the aggregate risk score, because every flag is anchored to the exact network request, triggering stimulus, and originating code location.

%% file: sections/08-related-work.tex
\section{Related Work}
\label{sec:related}

Our work sits at the intersection of dynamic and static extension analysis, empirical studies of store vetting and threat labels, and methodological best practices for malware evaluation.

\subsection{Dynamic Analysis of Extensions}

The closest line of work executes extensions in instrumented environments to observe runtime behaviour. Kapravelos et al.\ introduced Hulk~\cite{hulk}, which loads extensions into an instrumented browser, serves adaptive \emph{HoneyPages} tailored to extension expectations, and fuzzes event handlers, identifying 130 malicious and 4{,}712 suspicious extensions among 48{,}332 candidates. However, Hulk predates MV3 and its service-worker architecture, and it reports aggregate flag counts rather than false-negative rates on known malware. \sys{} retains the concept of target-aware test pages, adapts it to MV3 on an unmodified browser, and quantifies recall and misses against held-out sets of labelled extensions. At store scale, Jagpal et al.\ described WebEval~\cite{webeval}, Google's internal pipeline combining static, dynamic, and reputation signals to vet every new or updated submission, reporting a 96.5\% detection rate. Because WebEval is proprietary and evaluated against internal Google labels, external researchers cannot reproduce its pipeline or audit the semantics of its labels; in contrast, we provide an open system, evaluate it against external threat feeds, and manually audit what both alerts and misses represent.

A second group of dynamic systems applies machine learning or fine-grained taint tracking to runtime telemetry. Aggarwal et al.\ detected spying extensions using a recurrent neural network over sequences of browser API calls~\cite{aggarwal2018spy}, achieving 90\% precision and 93\% recall while uncovering 65 previously unknown spying extensions. However, supervised classifiers require labelled training corpora, and that study does not distinguish covert spying from disclosed functionality, which is precisely the distinction we examine through interpretable, rule-based detectors. Chen and Kapravelos built Mystique~\cite{chen2018mystique}, an in-engine V8 taint tracker that flagged 3{,}868 of 178{,}893 Chrome extensions for potential privacy leaks, while Xie et al.\ developed Arcanum~\cite{arcanum}, a Chromium-based dynamic taint tracker supporting MV3 that identified 3{,}028 extensions collecting sensitive user data. Both systems require custom browser builds, and Arcanum performs passive observation without interacting with pages or extensions, leaving trigger-dependent behaviours unexercised. \sys{} instead runs on an unmodified browser and actively stimulates extensions, trading intra-engine data-flow tracking for deployment portability and behavioural elicitation.

Closer to our instrumentation architecture, Bui et al.\ presented ExtPrivA~\cite{bui2023inconsistencies}, which automates Chromium via Playwright and the Chrome DevTools Protocol, visits honey pages, and attributes network requests using initiator call frames and \texttt{Origin} headers. While ExtPrivA identifies discrepancies between observed data flows and privacy policies, \sys{} extends attribution across asynchronous call stacks and MV3 service workers, introduces target-site bait pages and authentication stimuli, and evaluates behavioural risk scores against malware labels. Two further studies focus on measurement infrastructure: Pantelaios and Kapravelos migrated 517 malicious extensions to MV3 and executed them with Playwright~\cite{pantelaios2024mv3}, showing that 290 (56\%) remained functional after adding a web-accessible-resources declaration, while Somé introduced ProwseBox~\cite{some2025prowsebox}, a cross-browser framework for large-scale measurement of progressive web apps, service workers, and extensions. Neither evaluates detection against independent threat labels or audits root causes of false negatives, which form the core of our empirical contribution.

\subsection{Static Analysis and Machine Learning}

Static approaches inspect packaged source code and metadata without execution. Fass et al.\ proposed DoubleX~\cite{doublex} and Yu et al.\ presented CoCo~\cite{coco2023}; both identify vulnerable data flows between untrusted web pages and privileged extension contexts, with DoubleX flagging 278 of 154{,}484 extensions and confirming exploitability for 184. These tools target exploitable bugs in benign extensions rather than malicious intent, and they cannot observe logic delivered dynamically as remote data. Open tools such as ExtAnalysis~\cite{extanalysis} inspect an extension's code and metadata, and the now-offline CRXcavator~\cite{crxcavator} scored extensions for enterprise allow-listing, but neither captures runtime actions.

Differential static analyses examine how extensions evolve across releases. Pantelaios et al.\ detected malicious updates by diffing consecutive versions against the last known benign release~\cite{youvechanged}, though this requires access to complete version histories that archives often lack. Our audit reinforces why version granularity and removal reasons matter: most misses on aggregator lists involve clean versions or policy violations mislabelled as malware. Malicious extension updates also parallel software supply-chain attacks in package registries. Vu et al.\ detected injected code in PyPI releases by comparing distributed artifacts against upstream source repositories~\cite{vu2020supplychain}, capturing known attacks while reducing manual review effort by 97\%. Unlike open-source Python packages, however, browser extensions rarely link to public source repositories, and server-steered logic is absent from packaged code. \sys{} instead compares the runtime behaviour of a specific package version against its external label, similarly treating risk scores as a triage aid rather than an automated verdict.

Supervised machine learning directly confronts label noise and concept drift. Rosenzweig et al.\ trained classifiers on 7{,}140 malicious extensions from Chrome-Stats~\cite{rosenzweig}, achieving roughly 98\% accuracy on historical test splits but missing 54--79\% of 2023 malware (compared with 4--6\% on earlier samples). They attribute this degradation to concept drift, underscoring the need for continuously refreshed labels. We investigate the complementary question for rule-based dynamic analysis: on held-out evaluation sets, how much malicious behaviour does runtime observation recover, and what accounts for the remaining misses?

\subsection{Studies of Store Vetting and Label Noise}

Several empirical studies examine the reliability of store vetting and public threat labels. Hsu et al.\ analysed historical Chrome-Stats records~\cite{hsu2024cws} and identified 26{,}014 security-noteworthy extensions (including 10{,}426 removed for malware and 15{,}404 for policy violations), many of which persisted in the store for extended periods. Because their labels derive from store removal records, they were not validated against observed runtime actions. Moreno et al.\ compared store removal labels against code similarity clusters~\cite{simext}, finding that near-identical extensions receive inconsistent labels and that commercial anti-malware engines detect only about 1\% of extensions labelled as malware by the store. Similarly, Chaudhry et al.\ compared extensions across browser stores and showed that most removed extensions lack public threat labels~\cite{chaudhry2026}. Whereas those studies infer label noise from metadata and static similarity, we provide direct runtime evidence by verifying what each audited flagged or missed extension actually executes and whether that behaviour aligns with its assigned label.

\subsection{Sandbox Evasion and Evaluation Methodology}

A recurring concern for dynamic analysis is environment-aware evasion. Ruggia et al.\ measured anti-analysis checks in Android applications using a probe-based sandbox~\cite{ruggia2024evasive}, finding that 14\% of malicious and 4\% of benign apps suppress activity when evasion checks go unmitigated. Whether browser extensions exhibit comparable evasion rates was previously unclear; our pilot study and audits find little evidence of sandbox evasion, largely because malicious logic in our datasets was either absent from the packaged version or gated by a remote server, leaving minimal client-side code to conceal.

Finally, our experimental design adheres to established guidelines for security evaluations. Rossow et al.\ outlined prudent practices for malware experiments, including separating malware families across development and test sets and systematically analysing false positives and false negatives~\cite{rossow2012prudent}, while Arp et al.\ catalogued common methodological pitfalls such as sampling bias, label inaccuracy, and the base-rate fallacy~\cite{arp2022dos}. We operationalise these principles through held-out test sets, an analysis protocol fixed prior to execution, deployment base-rate projections, and manual audits of alerts and misses.

\medskip
\noindent\fbox{\parbox{\dimexpr\linewidth-2\fboxsep-2\fboxrule}{%
\textbf{Summary:} Prior dynamic analyses of browser extensions report aggregate alert counts, while prior measurement studies demonstrate that store and aggregator labels are noisy; however, none cross-checks observed runtime behaviour against external labels to explain why dynamic detectors miss labelled extensions. \sys{} bridges this gap by executing MV3 extensions with target-aware stimuli and asynchronous attribution on held-out sets, and by auditing both alerts and misses against package versions and label provenance.}}

%% file: sections/09-threats.tex
\section{Threats to Validity}
\label{sec:threats}

\paragraph{Internal Validity.}
Our evaluation relies on two sessions of the same language model as raters, which may introduce shared systematic biases that inter-rater agreement does not rule out. An author adjudicated rater disagreements using the cited evidence without being blind to the classification results, and the flag audit was only partially blind because behaviour keys in the trace can hint at an extension's source dataset and the second rater saw some of the first rater's findings for four detectors prior to rating. Furthermore, many flags lie close to the decision threshold, causing counts to shift when weights are uniformly scaled as shown in Table~\ref{tab:sensitivity}. Two design choices also introduce overfitting risks: the attribution correction was developed after inspecting Public-List Set 1 and the benign sets (so results with the correction on these sets are exploratory), and the coverage sensors were designed on the removed set, which shares campaigns with 25 of the 33 extensions in the vendor set and thus tests new samples of known campaigns rather than entirely novel ones. Finally, execution and instrumentation constraints limit observation fidelity: each extension ran once per configuration against live servers whose responses may vary over time; the sign-in stimulus never triggered an actual login outside synthetic tests; and sensor caps (150 records per kind per page, reached by ten extensions; 200-character string truncation; and 50 header operations per static rule set, reached by three vendor-set extensions and responsible for one miss) truncate some runtime activity.

\paragraph{Construct Validity.}
Labels are associated with extension IDs rather than specific versions, whereas we analyse a single version per extension that often differs from the reported one. In addition, the definition of ``malicious'' varies across Google, security vendors, and aggregators; to avoid conflating inconsistent criteria, we report results per source rather than merging them. Lastly, we assume popular, well-rated extensions are benign without manual verification, and our random store sample lacks ground-truth labels altogether.

\paragraph{External Validity.}
Our study is restricted to Chrome MV3 extensions, so our findings may not generalise to other browsers or manifest versions. Our malicious datasets are also small, particularly in the Malware tier, and are limited to extensions still retrievable from public archives; because archives preserve few historical snapshots of removed extensions, our datasets are biased toward late versions. Moreover, \sys{} does not stimulate searches initiated from the browser address bar. Finally, we do not compare \sys{} directly against prior systems because Hulk predates MV3 and WebEval is not publicly available, relying instead on ablation comparisons across configurations of our own system.

%% file: sections/10-conclusion.tex
\section{Conclusion}
\label{sec:conclusion}

We presented \sys{}, an open dynamic-analysis framework for MV3 extensions, and evaluated it across held-out sets of labelled malicious and benign extensions under an analysis protocol fixed in advance. Our experiments show that dynamic recall depends directly on whether the analysed package contains the reported malicious logic: \sys{} flags approximately 3\% of extensions on public aggregator lists, compared with nine of 16 removed extensions containing visible malicious code. Through a systematic manual audit, we found that misses on aggregator lists stem primarily from version mismatches and non-malware policy violations rather than sandbox failures, whereas misses on confirmed malware arise from specific unobserved communication channels rather than environment-aware evasion. Instrumenting those channels increased overall recall on a held-out vendor set from nine to 12 of 33 extensions, and from six to nine of the 12 packages with visible malicious code. Threat-intelligence feeds should therefore specify exact package versions and removal reasons, benchmark evaluations should disaggregate metrics by label provenance, and dynamic behaviour scores should prioritise human triage rather than issue automated verdicts. Our implementation, audit protocols, and evaluation artifacts are available at \url{https://anonymous.4open.science/r/xtlens-artifact/}.

%% file: sections/appendix-open-science.tex
\section{Open Science}
\label{app:open-science}

We share an anonymised artifact at
\url{https://anonymous.4open.science/r/xtlens-artifact/}.
It contains the source code of \sys{}, the container build files, the
detectors and the re-scoring tool, synthetic test extensions that exercise
every detector, the analysis scripts, per-extension results under anonymous
codes, the anonymised selection criteria and analysis plans, and the audit
protocols with both raters' labels and the adjudicated labels.
It does not contain extension packages, raw traces, or the IDs of the
malicious sets: the packages are malware, and the traces contain data that
the extensions sent to live servers.
The artifact will remain available throughout the review period.

%% file: sections/appendix-ethics.tex
\section{Ethical Considerations}
\label{app:ethics}

We executed all potentially malicious extensions exclusively inside ephemeral, isolated containers configured with a non-root user, dropped Linux capabilities, a strict \texttt{seccomp} profile, and the Chromium sandbox enabled; no evaluated extension was ever installed in a personal browser. Because server-steered behaviour is central to our investigation, extensions were permitted to contact their remote endpoints, but they interacted solely with synthetic data: honey credentials, session tokens, and fabricated account metadata generated specifically for this study. We used no real user accounts and blocked authentication requests to real identity providers, preventing any third-party accounts from being accessed or created. Each extension executed only a small number of times for a few minutes per run, generating no more traffic to remote servers than a handful of ordinary installations while transmitting exclusively synthetic payloads. Furthermore, all simulated bait hosts were served locally within our sandbox environment, ensuring that no requests reached the legitimate external services they mimic.

All extension packages in our datasets were obtained from public archives, public threat-intelligence reports, or the Chrome Web Store. We withhold the names of popular extensions flagged by \sys{}, as a behavioural flag serves only as a triage signal rather than a definitive verdict and public naming could unfairly harm legitimate developers. For the single extension in our benign set that both raters adjudicated as malware, we responsibly disclosed our findings to the Chrome Web Store. Finally, the large language models used during our audit processed only packaged extension code and synthetic execution traces generated by our harness; no personal data from real users was collected or exposed, and no human subjects participated in this study.